\documentclass[runningheads]{llncs}
\usepackage[T1]{fontenc}
\usepackage{graphicx}
\usepackage{booktabs}
\usepackage{amsmath}
\usepackage{xcolor}
\usepackage[hidelinks]{hyperref}
\usepackage[capitalise]{cleveref}

\begin{document}

\title{Metamorphic and Reference-Free Evaluation of a Hybrid LLM Causal Discovery Pipeline on Alzheimer's Cohorts}
\titlerunning{Evaluating a Hybrid Causal Discovery Pipeline}

\author{Vaishnavi Jadhav\inst{1} \and
Wenrui Hao\inst{2} \and
Lu Cheng\inst{2}\\
for the Alzheimer's Disease Neuroimaging Initiative\thanks{Data used in preparation of this article were obtained from the Alzheimer's Disease Neuroimaging Initiative (ADNI) database (adni.loni.usc.edu). As such, the investigators within the ADNI contributed to the design and implementation of ADNI and/or provided data but did not participate in analysis or writing of this report. A complete listing of ADNI investigators can be found at \url{http://adni.loni.usc.edu/wp-content/uploads/how_to_apply/ADNI_Acknowledgement_List.pdf}.}}
\authorrunning{V. Jadhav et al.}

\institute{University of Illinois Chicago, Chicago, IL, USA\\
\email{vjadh4@uic.edu}
\and
Pennsylvania State University, University Park, PA, USA}
\maketitle

\begin{abstract}
LLMs are increasingly used for causal discovery, alone or as agents. Since an LLM's answer is hard to verify, a hybrid pipeline grounds it in a statistical algorithm. The algorithm decides from the data what it can, and the LLM fills in the remaining directions from the literature without overruling the data. Standard metrics score only the final graph and offer no insight into whether the LLM helped. The LLM can contribute only if the data leaves pairs undecided and it answers on them. We count both without a reference graph. Whether its answers are right is tested with the swap test, a metamorphic test that swaps the order of the two variables, which can expose an incorrect answer but not confirm a correct one. We report each F1 with its floor, the F1 of the complete graph, and gains with bootstrap intervals. We use two real Alzheimer's cohorts. On ADNI, the data leaves no pair undecided, and the literature almost never commits when asked. On NACC, the literature commits and directed F1 increases from 0.133 to 0.400, but the interval includes zero, and the swap test shows that the directions matching the reference follow the listing order.
\end{abstract}

\section{Introduction}\label{sec:intro}

Constraint-based causal discovery cannot orient every edge~\cite{guo2020survey}: algorithms such as FCI~\cite{spirtes2000causation,zhang2008completeness} return an equivalence class, with some edges not fully oriented. Hybrid methods hand those edges to an LLM, which supplies a direction from its own knowledge~\cite{long2023imperfect,peng2026caution}. The hybrid we study has the LLM read the retrieved scientific literature instead, as do literature-only pipelines~\cite {zhou2025accelerating}. The LLM is meant to help where the data is undecided and not to overrule it.

Whether the LLM helped is hard to tell from the usual evaluation. Evaluation is a weak point of causal learning, largely because ground truth is scarce~\cite{cheng2022evaluation}. An F1 or SHD score against a reference graph judges only the final graph, so a hybrid's score can rise for reasons that have nothing to do with the literature. Language models can take a causal direction from the order in which two events are mentioned~\cite{joshi2024fallacies}, and their orientation answers favor the option listed first~\cite{lyu2025mosacd}. Existing hybrids filter this bias, but they do not measure what it contributed.

An LLM can contribute only if the data leaves pairs undecided and the LLM provides a direction on them; both can be counted without a reference graph. The directions themselves are tested with a swap test, a metamorphic test~\cite{chen2018metamorphic} in which listing the two variables in the opposite order must not change the answer. Every F1 is reported next to a floor, the F1 of the complete graph, and gains carry bootstrap intervals. We apply these checks to two Alzheimer's cohorts, ADNI and the NACC autopsy cohort, and report every pre-specified prediction, including those that failed.

On ADNI, the data leaves no pair undecided, and the literature, queried in both orders, almost never commits. On NACC, the literature commits and directed F1 rises from 0.133 to 0.400, but in the swap test on five pairs the votes went to whichever variable was listed first (31 to 0 and 27 to 1) on the same abstracts, so the gain followed the listing order. The two settings use different models and protocols, so we do not compare them.

\section{Related Work}\label{sec:related}
\paragraph{Hybrid causal discovery.}
``Hybrid'' causal discovery covers several designs, from combining algorithm families to adding machine-learning components. We study one of them, a constraint-based algorithm paired with an LLM. Some such hybrids let the LLM weigh in on any pair, as a constraint, a vote, or a prior~\cite{takayama2025integrating,kitson2026fusion,abdulaal2024cma}. Others restrict it to what the algorithm left undecided~\cite{long2023imperfect,peng2026caution,lyu2025mosacd}, the design we adopt. These guarded hybrids are evaluated on benchmark or synthetic networks, and none uses a real clinical cohort.

\paragraph{LLMs as causal reasoners, and order bias.}
ChatGPT ``is not a good causal reasoner, but a good causal interpreter''~\cite{gao2023chatgpt}. Language models fine-tuned on text can also infer causation from the order in which two events are mentioned~\cite{joshi2024fallacies}. MosaCD~\cite{lyu2025mosacd} and CauTion~\cite{peng2026caution} handle order effects by querying under both orderings, of the answer options in MosaCD and of the variables in CauTion, and keeping a direction only when the two agree, which treats the bias as noise to be filtered. We use the same swap as a diagnostic, in the sense of metamorphic testing~\cite{chen2018metamorphic}, and measure how much of a reported gain the bias accounts for. Abstracts themselves limit what an LLM can extract: in a systematic evaluation of observational health studies, ``associate'' was the most common linking word in abstracts~\cite{haber2022causal}.

\paragraph{Evaluating causal discovery.}
Simulated benchmarks can reward strategies that learn nothing causal~\cite{reisach2021beware}, structural metrics have blind spots~\cite{gentzel2019case}, and even the Sachs reference network has been treated as incomplete~\cite{mooij2020joint}. Constantinou~\cite{constantinou2019balanced} proposes a metric on which an empty or fully connected graph scores zero; we instead report standard F1 next to the F1 of the complete graph, for the skeleton and for directions. Our other checks are borrowed: negative controls from epidemiology~\cite{lipsitch2010negative} and bootstrap stability.

\paragraph{Causal discovery in Alzheimer's disease.}
Mechanistic models of Alzheimer's biomarkers, such as that of Zheng et al.~\cite{zheng2022datadriven}, fix a cascade ordering and fit its parameters. Shen et al.~\cite{shen2020challenges} instead learn the structure on ADNI and show that background knowledge improves recovery, and Zhou et al.~\cite{zhou2025accelerating} build a biomarker network from the literature with retrieval-augmented LLMs. To our knowledge, no prior work applies causal discovery to NACC's neuropathology data.

\section{The Hybrid and Its Checks}\label{sec:conditions}

\subsection{The Division of Labor}\label{sec:division}

\begin{figure}[t]
\centering
\includegraphics[width=\textwidth]{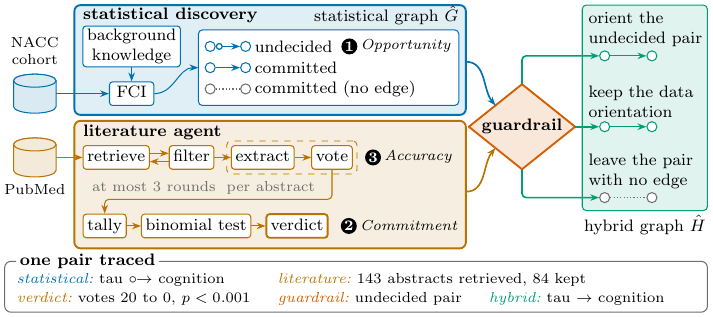}
\caption{The guarded hybrid and its checks. The numbered tags mark where each check applies.}\label{fig:pipeline}
\end{figure}
Let $G^{*}$ be the unknown causal graph of the population that the cohort represents; a reference graph approximates it. A discovery algorithm, run on the data with optional background knowledge (e.g., that APOE4 has no causes; \cref{sec:setup}), returns the \emph{statistical graph} $\hat{G}$, which represents an equivalence class (a PAG, for FCI~\cite{spirtes2000causation,zhang2008completeness}). We write $\hat{G}(X,Y)$ for the edge that $\hat{G}$ places between $X$ and $Y$, possibly none, and $\operatorname{adj}(\hat{G})$ for its set of adjacent pairs. A split rule divides the set of variable pairs $\mathcal{P}$ into \emph{committed} pairs $\mathcal{C}$ and \emph{undecided} pairs $\mathcal{U} = \mathcal{P} \setminus \mathcal{C}$. In our instance, a pair is committed if it is non-adjacent, directed, or bidirected in $\hat{G}$, and every other pair, whose edge has a circle mark or is undirected, is undecided. Given a pair, the LLM reads the literature and either returns a direction or abstains. The \emph{hybrid graph} $\hat{H}$ satisfies
\begin{equation}\label{eq:guardrail}
\hat{H}(X,Y) = \hat{G}(X,Y) \quad \text{for all } \{X,Y\} \in \mathcal{C},
\qquad
\operatorname{adj}(\hat{H}) = \operatorname{adj}(\hat{G}).
\end{equation}
This is the \emph{guardrail} (\cref{fig:pipeline}): a direction from the literature is applied only to an undecided pair, where it replaces the whole edge, a design we take from earlier hybrids~\cite{long2023imperfect,peng2026caution,lyu2025mosacd}.

\subsection{Conditions and Checks}\label{sec:three}
Under the guardrail, the literature can improve $\hat{G}$ only if the data leaves some pairs undecided, the LLM returns directions on them, and those directions are correct. Each can be checked without a reference graph.

\paragraph{Undecided pairs and LLM answers (tags 1 and 2).}
Some pairs must be undecided, $\mathcal{U} \neq \emptyset$, and on them the LLM must return directions instead of abstaining. The checks are two counts: the size of $\mathcal{U}$ before any LLM call, over all pairs and over any pairs of particular interest, and the number of directions the LLM returns. When it abstains, the reasons it gives for each vote show whether the abstracts state no direction or the model failed to find one.

\paragraph{Correct directions (tag 3).}
The directions the LLM returns must be correct. A reference graph checks this directly where one exists, and two checks work without one. The first is the \emph{swap test}. Metamorphic testing alleviates the test oracle problem, in which the correct output of a system is unknown, by checking a relation that must hold between the outputs for related inputs~\cite{chen2018metamorphic}. Here the unknown output is the true direction, and the relation is that listing the two variables in the opposite order must not change the direction the LLM returns. A violation shows that the answer does not rest on the evidence; passing does not show that it is correct. The second check compares the LLM's directions with the arrowheads that $\hat{G}$ already draws on undecided edges: where a direction reverses one, either the LLM or the data is wrong.

\paragraph{Necessity.}\label{sec:necessary}
By \eqref{eq:guardrail}, $\hat{H}$ and $\hat{G}$ differ only on undecided pairs, so at most $|\mathcal{U}|$ pairs can change the score. If $\mathcal{U}$ is empty, $\hat{H} = \hat{G}$, and even an oracle literature that always returns the correct direction cannot help. If the LLM abstains on every undecided pair, $\hat{H} = \hat{G}$ again. If it commits but is wrong, the change is a loss; and if its directions follow the order in which the variables are listed, any gain depends on that order rather than on the evidence.

The \emph{ceiling} is one further property that bounds what a guarded hybrid can achieve: on a committed pair, $\hat{H}$ is correct only if $\hat{G}$ already was, so the guardrail keeps every error $\hat{G}$ makes there. On a real cohort, $\hat{G}$ can be wrong where it commits, because of selection, censored measurements, or a small sample. We check committed marks with \emph{negative controls}~\cite{lipsitch2010negative}, dependencies that should be absent in the population (e.g., between APOE4 and age), and with \emph{bootstrap stability}, the fraction of resamples in which a mark recurs.

\section{Setup}\label{sec:setup}

\paragraph{Cohorts.}
We use two Alzheimer's cohorts (\cref{tab:vars}). Data used in the preparation of this article were obtained from the Alzheimer's Disease Neuroimaging Initiative (ADNI) database (adni.loni.usc.edu). The ADNI was launched in 2003 as a public-private partnership, led by Principal Investigator Michael W. Weiner, MD. For up-to-date information, see www.adni-info.org. From ADNI~\cite{petersen2010adni} we rebuild the baseline cohort of Shen et al.~\cite{shen2020challenges}: 1,008 participants from ADNI1, ADNIGO, and ADNI2 with complete APOE4, CSF, and FDG-PET measurements. CSF values beyond the assay limits are set just outside the observed range, which affects 172 A$\beta_{42}$ values and two p-tau values. From NACC~\cite{beekly2007nacc} we take the autopsy cohort: of 27,822 participants, 4,198 have a Braak stage and 2,167 have all seven variables. ADNI measures living participants, whereas the NACC variables are neuropathology recorded at death, so a construct such as amyloid is measured differently in the two cohorts. Each cohort has seven variables and therefore 21 pairs; on ADNI, the six pairs among ab42, ptau, fdg, and dx form the \emph{CORE} set. Patient-level data never left the compute cluster, and only variable names were sent to PubMed.

\begin{table}[t]
\caption{Variables in each cohort. Lower ab42 means more amyloid; dx is CN/SMC, EMCI/LMCI, or AD. Cognition in NACC is the sum of boxes of the CDR\textsuperscript{\textregistered} Dementia Staging Instrument at the last visit.}\label{tab:vars}
\centering\footnotesize
\begin{tabular}{@{}ll@{\qquad}ll@{}}
\toprule
\multicolumn{2}{c}{ADNI ($n=1{,}008$)} & \multicolumn{2}{c}{NACC ($n=2{,}167$)}\\
\cmidrule(r){1-2}\cmidrule(l){3-4}
Label & Measure & Label & Measure\\
\midrule
ab42  & CSF A$\beta_{42}$     & amyloid     & CERAD neuritic plaque score (0--3)\\
ptau  & CSF p-tau$_{181}$     & tau         & Braak stage (0--6)\\
fdg   & FDG-PET               & neurodeg    & brain weight (g)\\
dx    & diagnosis (3 groups)  & cognition   & CDR sum of boxes (0--18)\\
age   & years                 & cerebrovasc & arteriolosclerosis (0--3)\\
edu   & years of education    & lewy        & Lewy body pathology (0--3)\\
APOE4 & $\varepsilon$4 allele count & APOE4 & $\varepsilon$4 allele count\\
\bottomrule
\end{tabular}
\end{table}

\begin{figure}[t]
\centering
\includegraphics[width=\textwidth]{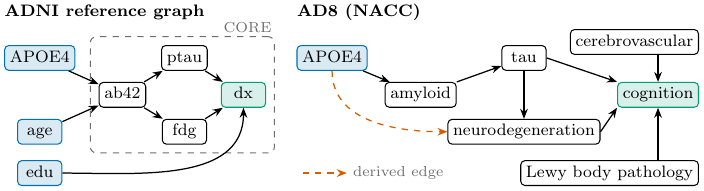}
\caption{The two reference graphs. Left: the ADNI reference graph of Shen et al.~\cite{shen2020challenges}, with the CORE pairs outlined. Right: AD8, with the derived edge APOE4~$\rightarrow$~neurodegeneration dashed. Exogenous variables are shaded blue and the outcome green.}\label{fig:refs}
\end{figure}

\paragraph{Reference graphs.}
On ADNI we score against the graph that Shen et al.~\cite{shen2020challenges} built from the literature and call their ``gold standard'' (their Fig.~2, with their two APOE indicators merged into one allele count, which turns two of their edges into one; sex, which is not a node of their graph, is omitted); we refer to it as the ADNI reference graph and note that it may be incomplete. On NACC we score against AD8, an eight-edge graph derived from the literature-synthesis graph of Zhou et al.~\cite{zhou2025accelerating} (\cref{fig:refs}). We revised it after the first NACC results existed, adopting every change proposed by a review that did not see our outputs, including adding amyloid~$\rightarrow$~tau and tau~$\rightarrow$~neurodegeneration and removing amyloid~$\rightarrow$~neurodegeneration, so we treat AD8 as an author-built reference. One edge, APOE4~$\rightarrow$~neurodegeneration, stands in for a path through neuroinflammation, a contributor to Alzheimer's pathogenesis~\cite{heneka2015neuroinflammation}, which neither cohort measures.

\paragraph{Statistical graph.}
We run FCI~\cite{spirtes2000causation} from causal-learn~\cite{zheng2024causallearn} with Fisher's $z$-test on rank-transformed data at $\alpha = 0.05$. We compare three configurations. FCI uses no background knowledge. FCI+APOE declares APOE4 exogenous, which forbids every edge into it. FCI+APOE/age/edu, used on ADNI only, also declares age and education exogenous, which removes the three adjacencies among these variables before any test. Edges at an exogenous variable are oriented by the knowledge alone, so their directions do not come from the data. As pre-specified, the split into committed and undecided pairs is read from the single full-sample graph.

\paragraph{Literature layer.}
For each pair, an LLM agent searches PubMed (60 abstracts per query, abstracts only), extracts structured evidence from each abstract, such as the temporal order and the authors' conclusion, and then votes on a direction for that abstract from the extracted evidence; it also decides whether to search again, for at most three rounds. A direction is admitted only if at least five abstracts receive a vote other than ``neither'' and the directional votes pass a two-sided binomial test at $0.05$, with no correction across pairs; otherwise the LLM abstains. Both cohorts use greedy decoding but different models, so we do not compare literature results across cohorts. On NACC, Mistral-7B-Instruct-v0.2~\cite{jiang2023mistral} queries each pair once, with the variables in one order, and the search passed no sort order to PubMed, so it retrieved the records most recently added to PubMed. The guarded hybrid combines FCI+APOE with these verdicts under the guardrail, and we also report an unguarded hybrid without it. On ADNI, gpt-oss-20b~\cite{openai2025gptoss} queries each pair in both orders and admits a direction only if each order passes the test and both name the same direction. Retrieval there is sorted by relevance, with a cap of 30 kept abstracts per order; the cap is a recorded deviation from the full pipeline. The guarded hybrid combines FCI+APOE/age/edu with the literature on the CORE pairs. Because no CORE pair is undecided there (\cref{sec:checks}), we also report the literature layer alone on the six CORE pairs.

\paragraph{Metrics.}
We report skeleton and directed F1, directed MCC~\cite{chicco2020mcc}, and the structural Hamming distance (SHD~\cite{tsamardinos2006mmhc}, counting a reversal once). Scoring is strict by default, so a partially directed edge contributes no orientation; a permissive variant that counts it as directed is reported as a sensitivity check. Each F1 is compared with its floor, the F1 of the complete graph: with $k$ reference edges among $N$ candidate pairs, it is $2k/(k+N)$, where $N = 21$ unordered pairs for the skeleton and $N = 42$ ordered pairs for directions. On a dense reference the floor is high (0.800 for the CORE skeleton), so F1 says little there, which is why we also report MCC. Intervals are the 2.5th to 97.5th percentiles over 200 bootstrap resamples. We recorded every experiment and its prediction in a dated decision log before running it, and we report the predictions that failed.

\section{Results}\label{sec:results}

\begin{table}[t]
\caption{Scores under strict scoring. ADNI is scored against the reference graph of Shen et al.~\cite{shen2020challenges}, NACC against AD8. Floors are the F1 of the complete graph (\cref{sec:setup}), and F1 scores above their floor are in bold. SHD was not computed for the unguarded hybrid. On CORE the guarded hybrid equals FCI+APOE/age/edu by construction.}\label{tab:scores}
\centering\footnotesize
\begin{tabular}{@{}llcccc@{}}
\toprule
Cohort and pairs & Arm & Skeleton F1 & Directed F1 & Directed MCC & SHD\\
\midrule
ADNI, all pairs & FCI              & \textbf{0.556} & 0.000 & $-0.145$ & 13\\
                & FCI+APOE         & \textbf{0.556} & \textbf{0.308} & $+0.183$ & 11\\
                & FCI+APOE/age/edu & \textbf{0.588} & \textbf{0.400} & $+0.271$ & 9\\
                & \emph{floor}     & 0.500 & 0.286 & & \\
\addlinespace
ADNI, CORE      & FCI              & 0.667 & 0.000 & $-0.316$ & \\
                & FCI+APOE         & 0.667 & 0.286 & $\phantom{+}0.000$ & \\
                & FCI+APOE/age/edu & 0.667 & 0.286 & $\phantom{+}0.000$ & \\
                & guarded hybrid   & 0.667 & 0.286 & $\phantom{+}0.000$ & \\
                & \emph{floor}     & 0.800 & 0.500 & & \\
\addlinespace
NACC            & FCI              & \textbf{0.571} & 0.000 & $-0.217$ & 15\\
                & FCI+APOE         & \textbf{0.571} & 0.133 & $-0.054$ & 14\\
                & guarded hybrid   & \textbf{0.571} & \textbf{0.400} & $+0.230$ & 11\\
                & unguarded hybrid & \textbf{0.571} & \textbf{0.519} & $+0.412$ & \\
                & \emph{floor}     & 0.552 & 0.320 & & \\
\bottomrule
\end{tabular}
\end{table}
\subsection{Standard Evaluation}\label{sec:std}
Judged by the scores usually reported (\cref{tab:scores}), background knowledge helps on both cohorts and the literature helps on NACC. Each added rule or layer raises directed F1 and lowers SHD: directed F1 reaches 0.400 on ADNI with both knowledge rules, and 0.400 on NACC with the literature (0.519 without the guardrail). The skeleton barely changes across arms, so the knowledge and the guardrail act mainly on orientations.

\subsection{Floors and Intervals}\label{sec:honest}
\paragraph{Against the floor.}
On the ADNI CORE pairs, every configuration falls below both floors (skeleton F1 0.667 against 0.800, directed F1 at most 0.286 against 0.500), and directed MCC is at best 0. Over all 21 pairs, FCI+APOE and FCI+APOE/age/edu clear the directed floor, but the two are identical on CORE, so everything the age and education rules add lies on pairs whose direction the knowledge itself sets. Two pre-specified predictions failed here: we expected only FCI+APOE/age/edu to clear the floor over all pairs, and we expected it to orient more CORE edges than FCI+APOE, but each orients one. On NACC, FCI and FCI+APOE fall below the directed floor of 0.320, and only the hybrids clear it.

\begin{figure}[t]
\centering
\begin{minipage}[b]{7.3cm}
\centering
\includegraphics{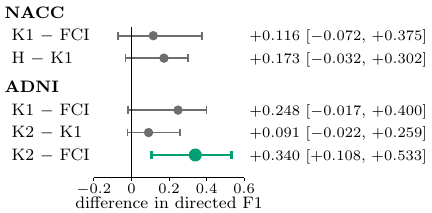}\\[-2pt]
{\small (a)}
\end{minipage}\hfill
\begin{minipage}[b]{4.7cm}
\centering
\includegraphics{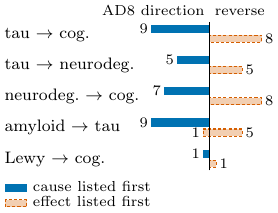}\\
{\small (b)}
\end{minipage}
\caption{(a) Differences in directed F1 under strict scoring, with bootstrap intervals; points are bootstrap estimates and so differ from the full-sample differences in \cref{tab:scores}. K1 is FCI+APOE, K2 is FCI+APOE/age/edu, and H is the guarded hybrid. (b) The swap test on five NACC pairs, in both listing orders on the same abstracts. Directional votes go to the first-listed variable in either order; 100 and 103 further votes were ``neither''.}\label{fig:results}
\end{figure}

\paragraph{Intervals.}
Of the five differences we bootstrap, only one excludes zero (\cref{fig:results}a): the combined gain of both knowledge rules over plain FCI on ADNI. Every single step, on either cohort, includes zero. That includes the literature's gain on NACC, which is below zero in 10 of 200 resamples and which we had pre-specified would lie above zero; under permissive scoring it is $+0.097$ $[-0.032, +0.257]$.

\paragraph{What the NACC gain consists of.}
The guarded hybrid admitted directions on five of the six undecided pairs. Three of them agree with AD8, and on exactly these three the votes favor whichever variable is listed first, in both orders and on the same abstracts (\cref{fig:results}b). Without them the gain becomes a loss, $-0.027$ $[-0.062, 0.000]$, negative in 189 of 200 resamples; we had pre-specified that it would fall to zero. The other two directions, amyloid~$\rightarrow$~cognition and tau~$\rightarrow$~Lewy body pathology, are wrong against AD8. Without the guardrail, directed F1 reaches 0.519, but the skeleton grows from 13 adjacencies to 20: the graph gains the two AD8 edges it lacked and five adjacencies that are not AD8 edges. Every literature verdict in that run came from a single listing order, so none of the additions has been swap-tested.

\subsection{Checking the Conditions}\label{sec:checks}

\paragraph{Undecided pairs and LLM answers.}
On ADNI, FCI+APOE/age/edu leaves no pair undecided, so the guarded hybrid equals it whatever the literature says (\cref{sec:necessary}), and even an oracle literature could not raise CORE directed F1 above 0.286. FCI+APOE leaves two pairs undecided, both outside CORE. On NACC, FCI+APOE leaves 6 of the 21 pairs undecided, all partially directed (o$\rightarrow$): amyloid, tau, neurodegeneration, and Lewy body pathology with cognition, and tau with Lewy body pathology and with neurodegeneration. Asked anyway on ADNI, with retrieval sorted by relevance, the literature returned 729 papers for the six CORE pairs, yet only 8 of 534 votes named a direction, no pair passed the test in both orders, and the literature alone drew no edge; we had pre-specified that it would orient at least two of the four reference edges. The reasons the model gave place the silence in the abstracts: in test runs on ab42~$\times$~ptau, 168 of 172 votes were ``neither'', and the reason given for each was classified as an association or a prediction reported without a direction. On NACC, the literature committed to 5 directions on the 6 undecided pairs, although its unsorted search read mostly the newest papers (59.7\% of its cached abstracts are from 2026). So on ADNI neither condition holds, and on NACC both do.

\paragraph{Correct directions.}
The swap test reran five NACC pairs in both listing orders on the same cached abstracts (\cref{fig:results}b); all five are AD8 edges, and one, Lewy body pathology with cognition, is a positive control. The evidence that Mistral extracts from each abstract names the same cause in both orders (21 of 24 and 25 of 28 fields), but its votes go to whichever variable is listed first (31 to 0 and 27 to 1). The model reads the abstracts consistently, and the order bias enters at the vote. We use AD8 only to label the cause, so this result does not depend on AD8 being correct. A second, pre-specified test gives both models the raw abstracts for tau with cognition and tau with neurodegeneration. Under the pipeline's wording, Mistral names the first-listed variable in 34 of 51 answers that name a cause, and gpt-oss in 25 of 49. Under a wording that states the order is arbitrary and shuffles the options, gpt-oss names it in 16 of 30, while Mistral mostly stops naming a cause (58 of its 93 parsed answers are ``neither''). Two committed directions also reverse an arrowhead that FCI+APOE had drawn, on tau with neurodegeneration and on tau with Lewy body pathology. The directions on NACC therefore fail the swap test.

\paragraph{The data where it commits.}
The guardrail protects the committed pairs, so their marks cap any hybrid (\cref{sec:necessary}), and neither of our checks can vouch for them. The negative control detects selection: APOE4 is fixed at conception and should be unrelated to age in an unselected cohort, yet their Spearman correlation is $-0.131$ [$-0.194$, $-0.067$] in ADNI and $-0.131$ [$-0.171$, $-0.091$] in NACC. In NACC, where age is age at death, part of this may be a real effect of APOE4 on survival; in ADNI, where age is age at enrollment, it points to selection. Bootstrap stability does not separate the marks that disagree with the reference from those that agree: of the 9 pairs where FCI+APOE/age/edu disagrees with the ADNI reference graph, 2 recur in all 200 resamples, 2 more in over 80\%, and 5 in 14\% to 71\%, while the other 12 recur in 60\% to 100\%. A stable mark that disagrees, such as age~$\rightarrow$~fdg, may also be a gap in the reference. FCI+APOE fitted separately in each of the nine NACC centers with at least 100 complete cases, a threshold fixed in advance, gives graphs that share only one adjacency (median pairwise Jaccard similarity 0.25). The ceiling is therefore uncertain on both cohorts, and nothing we ran identifies the wrong marks before scoring.

\section{Discussion}\label{sec:discussion}

\paragraph{Standard evaluation.}
F1 and SHD reward any edge that matches the reference graph, whatever produced it. The floor showed that every arm on CORE, and both NACC baselines on directions, score below a graph that contains every edge. The intervals showed that four of the five gains include zero, and the swap test showed that the three NACC directions agreeing with AD8 follow the listing order. A gain over a baseline is therefore not, by itself, evidence that the literature contributed.

\paragraph{Removing the bias.}
A wording that removes the order cue makes Mistral mostly stop naming a cause. Requiring both orders to agree, as we did on ADNI, leaves the literature almost never committing, because most abstracts report an association without a direction. A literature layer that answers only when the evidence supports it may therefore have little to say on the pairs the data leaves open.

\paragraph{The guardrail.}
Without the guardrail, the NACC graph gained adjacencies that are mostly not AD8 edges, so it did its job there. It is a fixed rule on the full-sample graph, however, so it also keeps every error the data makes where it commits, and neither the negative control nor bootstrap stability flagged those errors in advance. How to decide which marks deserve protection remains open.

\paragraph{Limitations.}\label{sec:threats}
Our reference graphs are imperfect, as reference graphs for real data often are~\cite{mooij2020joint,guo2020survey}: AD8 is author-built and was revised after the first NACC results existed, and the ADNI reference graph may be incomplete. FCI's marks encode ancestral relations while both references list direct edges, so a direction such as amyloid~$\rightarrow$~cognition counts as wrong although amyloid is an ancestor of cognition in AD8. The two counts and the swap test use no reference graph, so the central findings do not rest on either reference; the scores and the floors do. Model, retrieval, and cohort differ together between our two settings, so we cannot attribute a difference to any one of them. Both models are small, and a larger model may vote differently, but the checks are cheap and can be rerun for any model. The agent reads only abstracts, the vote test is not corrected across pairs, and the intervals rest on 21 pairs and 200 resamples. The NACC autopsy cohort is selected by construction, and its graphs differ across centers (\cref{sec:checks}).

\section{Conclusion}\label{sec:conclusion}
A hybrid assumes that the algorithm commits where the data can decide and the LLM fills in the rest from the literature. We checked that assumption on two Alzheimer's cohorts without a reference graph, by counting the undecided pairs, counting the directions the LLM returned, and swapping the variable order. On ADNI the LLM had nothing to decide and almost never answered. On NACC it answered, and its gain followed the order in which the variables were listed. A hybrid pipeline therefore cannot assume that the LLM's share holds on a new dataset and has to check it each time. These results do not rule out that LLMs help causal discovery. They do mean that a hybrid's score should come with the two counts, the swap test, the floor, and an interval. NACC's autopsy data make a demanding test bed, because selection and measurement problems are evident in them. We plan to build the checks into the pipeline so they run before any score is reported, and to test them on NACC's clinical data, further datasets, full-text literature, and larger models.

\subsubsection*{Acknowledgments}
{\footnotesize
The NACC database is funded by NIA/NIH Grant U24 AG072122. NACC data are contributed by the NIA-funded ADRCs: P30 AG062429 (PI James Brewer, MD, PhD), P30 AG066468 (PI Oscar Lopez, MD), P30 AG062421 (PI Teresa Gomez-Isla, MD), P30 AG066509 (PI Thomas Grabowski, MD), P30 AG066514 (PI Mary Sano, PhD), P30 AG066530 (PI Helena Chui, MD, Arthur Toga, PhD), P30 AG066507 (PI Marilyn Albert, PhD), P30 AG066444 (PI David Holtzman, MD), P30 AG066518 (PIs Lisa Silbert, MD, Kevin Duff, PhD), P30 AG066512 (PI Thomas Wisniewski, MD), P30 AG066462 (PI Scott Small, MD), P30 AG072979 (PI David Wolk, MD), P30 AG072972 (PIs Charles DeCarli, MD, Rachel Whitmer, PhD), P30 AG072976 (PI Andrew Saykin, PsyD), P30 AG072975 (PI Julie Schneider, MD, MS), P30 AG072978 (PI Ann McKee, MD), P30 AG072977 (PI Robert Vassar, PhD), P30 AG066519 (PI Joshua Grill, PhD), P30 AG062677 (PIs Brad Boeve, MD, Ronald Petersen, MD, PhD), P30 AG079280 (PI Jessica Langbaum, PhD), P30 AG062422 (PI Gil Rabinovici, MD), P30 AG066511 (PI Allan Levey, MD, PhD), P30 AG072946 (PI Linda Van Eldik, PhD), P30 AG062715 (PI Sanjay Asthana, MD, FRCP), P30 AG072973 (PI Russell Swerdlow, MD), P30 AG066506 (PIs Glenn Smith, PhD, ABPP, David Lowenstein, PhD, Ranjan Duara, MD), P30 AG066508 (PIs Stephen Strittmatter, MD, PhD, Christopher Van Dyck, MD), P30 AG066515 (PI Victor Henderson, MD, MS), P30 AG072947 (PI Suzanne Craft, PhD), P30 AG072931 (PI Henry Paulson, MD, PhD), P30 AG066546 (PIs Sudha Seshadri, MD, Gladys Maestre, MD, PhD), P30 AG086401 (PI Erik Roberson, MD, PhD), P30 AG086404 (PI Gary Rosenberg, MD), P30 AG086403 (PI Angela Jefferson, PhD), P30 AG072958 (PIs Heather Whitson, MD, Gwenn Garden, MD, PhD), P30 AG072959 (PI Jagan Pillai, MD, PhD), P30 AG092752 (Ihab Hajjar, MD, MS).

Data collection and sharing for the Alzheimer's Disease Neuroimaging Initiative (ADNI) is funded by the National Institute on Aging (National Institutes of Health Grant U19 AG024904). The grantee organization is the Northern California Institute for Research and Education. In the past, ADNI has also received funding from the National Institute of Biomedical Imaging and Bioengineering, the Canadian Institutes of Health Research, and private sector contributions through the Foundation for the National Institutes of Health (FNIH) including generous contributions from the following: AbbVie, Alzheimer's Association; Alzheimer's Drug Discovery Foundation; Araclon Biotech; BioClinica, Inc.; Biogen; Bristol-Myers Squibb Company; CereSpir, Inc.; Cogstate; Eisai Inc.; Elan Pharmaceuticals, Inc.; Eli Lilly and Company; EuroImmun; F. Hoffmann-La Roche Ltd and its affiliated company Genentech, Inc.; Fujirebio; GE Healthcare; IXICO Ltd.; Janssen Alzheimer Immunotherapy Research \& Development, LLC.; Johnson \& Johnson Pharmaceutical Research \& Development LLC.; Lumosity; Lundbeck; Merck \& Co., Inc.; Meso Scale Diagnostics, LLC.; NeuroRx Research; Neurotrack Technologies; Novartis Pharmaceuticals Corporation; Pfizer Inc.; Piramal Imaging; Servier; Takeda Pharmaceutical Company; and Transition Therapeutics.

This work is supported by the National Science Foundation (NSF) under Grants \#2533995 and \#2533996 and by the National Institutes of Health (NIH) under Grant \#R01AG091762.

The authors used an AI assistant (Claude, Anthropic) to help draft, shorten, and edit text and to check citations and internal consistency. The authors reviewed all content and take full responsibility for it.
\par}
\bibliographystyle{splncs04}
\bibliography{refs}   
\end{document}